\documentclass[11pt,a4paper]{article}
\usepackage[margin=25mm,headheight=14pt]{geometry}
\usepackage[T1]{fontenc}
\usepackage[utf8]{inputenc}
\usepackage{lmodern,microtype}
\usepackage{amsmath,amssymb,amsthm}
\usepackage{booktabs,tabularx,longtable,array}
\usepackage{enumitem,xcolor,graphicx,fancyhdr,url}
\usepackage[hidelinks,pdfauthor={Maksym Nechepurenko},pdftitle={Bounds on Trading Exposure in Event Contracts: Position Limits, Accountability Levels, and Incentives to Influence Outcomes},pdfsubject={Position limits and accountability levels in event contracts},pdfkeywords={prediction markets, outcome influence, position limits, position accountability, open interest}]{hyperref}
\usepackage{bookmark,xurl}
\usepackage{needspace}
\setlist[itemize]{leftmargin=1.5em,itemsep=2pt,topsep=3pt}
\setlist[enumerate]{leftmargin=1.7em,itemsep=3pt,topsep=3pt}
\newtheorem{proposition}{Proposition}

\newcolumntype{Y}{>{\raggedright\arraybackslash}X}
\newcolumntype{P}[1]{>{\raggedright\arraybackslash}p{#1}}
\newcommand{\src}[2]{\href{#1}{#2}}

\title{\vspace{-12mm}\textbf{Bounds on Trading Exposure in Event Contracts}\\[4pt]
\large Position Limits, Accountability Levels, and Incentives to Influence Outcomes}
\author{Maksym Nechepurenko\\
\small Research Department of Devnull FZCO, Dubai, UAE\\
\small \href{mailto:maksym@devnull.ae}{maksym@devnull.ae}\\
\small ORCID: \href{https://orcid.org/0000-0002-9515-8841}{0000-0002-9515-8841}}
\date{6 December 2026\thanks{Companion to arXiv:2605.10486v2 (29 July 2026). Sources and data checked through 6 December 2026.}}
\begin{document}
\maketitle
\vspace{-6mm}
\begin{abstract}
A trader's expected settlement gain from influencing the outcome of a binary event contract depends on the number of contracts held. An exchange may instead express its position controls in dollars at risk. We compare published controls and derive the quantities permitted by stake and contract-count limits calibrated to the same worst-case winning profit. Using public executions and open interest, we bound the acquisition cost and face amount of a fully funded position. In one presidential speech market, a word contract carried more than \$86,000 in closing face amount on the YES side, while all YES purchases together cost about \$952. In an initial sample of 520 earnings-call word contracts, reported purchases ruled out the ordinary \$25,000 per-strike accountability level on both sides under the acquisition-cost interpretation. For a second sample of 174 contracts, the test specified in a timestamped protocol left one YES side unresolved. A post hoc bound on simultaneously outstanding contracts, checked against minute observations and executions, ruled out a position of that size there as well. Account ownership and the effect of a speaker's actions on settlement probabilities remain unobserved.
\end{abstract}

\section{Introduction}
A trader who holds a claim paying one dollar on a particular outcome gains from an action that raises the probability of that outcome. Applying this observation requires knowing the trader's position. A number printed in a contract specification can measure the amount at risk, the face amount payable, or the number of contracts. It may also give the exchange grounds to request information or order a reduction. Two exchanges can therefore print the same dollar amount while referring to different economic exposures and different obligations.

This paper examines the position term in the model of outcome influence in Nechepurenko \cite[July revision, \S5]{july}. Jonker and Victoria propose comparing the cost of lawful influence with the maximum payoff available under the terms, position limits and anticipated open interest \cite{jv}. In its rule approved on 4 December 2026, the Commodity Futures Trading Commission (CFTC) discussed this comparison among regulatory alternatives. The approved text contains no such general factor. Appendix F separately addresses participants' influence over a sporting event and the availability of independently verifiable settlement data \cite[pp.~427--429, Appendix~F]{final}. In September, staff guidance on mention contracts had encouraged exchanges to identify potential controllers and calibrate position controls and surveillance to the particular risks they pose \cite[pp.~4--5]{staff}.

A presidential speech and two exchange-labelled weeks of corporate earnings calls let us compare three ways to bound a position. Lifetime volume gives a first bound in contracts. Executed prices give a tighter bound on the cost of a cheap side. Changes in open interest bound the number of units that can be outstanding at once, even when the same units trade repeatedly. One high-turnover strike in the second cohort lets us distinguish these last two quantities empirically. Each word strike is a separate market. Several strikes in the same event can depend on one speaker.

\section{Trading exposure and the event that determines payment}
Let a pre-existing, fully funded long position contain $n$ claims paying one dollar on a favourable final determination and zero otherwise. Let $p$ denote average acquisition price per unit, and let $q_0,q_1$ be the probabilities of that determination under ordinary conduct and under an alternative action. For a risk-neutral holder through settlement, before costs and sanctions, the two quantities of interest are
\begin{align}
 T(n)&=n(q_1-q_0), &&\text{incremental expected settlement payoff},\label{eq:incr}\\
 W(n,p)&=n(1-p), &&\text{trading profit conditional on winning}.\label{eq:profit}
\end{align}
The entry cost cancels across actions in (\ref{eq:incr}) and is deducted in (\ref{eq:profit}). If the actor can ensure YES, $q_1=1$. The two expressions coincide in that case when $q_0=p$. For instance, a holder buying at $p=0.05$ with $q_0=0.20$ and $q_1=1$ earns $0.95n$ on a win while the action adds $0.80n$ to expected settlement payoff. The original May version and the July revision of the companion paper give the forced-outcome and probability-shift formulations, respectively \cite{july}. Jonker and Victoria use a maximum available payoff in their proposed regulatory text and a change in expected payoff in its economic rationale \cite[p.~4]{jv}. Equations~(\ref{eq:incr}) and~(\ref{eq:profit}) make the price and probability assumptions explicit when translating between these quantities.

\paragraph{The settlement event.} The state in (\ref{eq:incr}) is the settlement specified by the contract. A real-world act, its observation, the initial determination and the terminal payout can occur at different times. Nechepurenko \cite[\S\S2--3, 6]{finality} reconstructs these public states on Kalshi and shows why even an exact terminal timestamp can leave the path to it undetermined. The study also distinguishes venue finality from a cash posting in a member account. Here the payoff map is evaluated at the terminal contractual state. If a spoken word affects the underlying event but falls outside the recorded source, time window or adjudication rule, an effect on the underlying need not produce the same $\Delta q$ in (\ref{eq:incr}). A concrete example is the November SEATSCONGRESS amendment: it leaves the accountability level unchanged but permits eligible strikes to expire earlier using a documented seat-count floor \cite[SEATSCONGRESS, pp.~7--8]{laterfilings}. Holding the size control fixed does not hold the settlement mapping fixed.

\paragraph{Choice of holdings.} On a common feasible set $X$ let $M_a=\max_{x\in X}\{E_a f_x-\kappa(x)\}$, where $f_x$ is the portfolio's joint state-contingent payoff and entry cost $\kappa$ is action-independent. If $x_a$ is optimal under act $a$ and $T(x)=E_1 f_x-E_0 f_x$, evaluating both objectives at the same feasible choice gives
\[
 T(x_0)\ \leq\ M_1-M_0\ \leq\ T(x_1).
\]
For a fixed portfolio, the payoff increment is at most total variation distance between the two laws times the range of $f_x$: subtract the minimum payoff and sum the positive and negative probability changes separately. A strict reversal of preferences additionally requires that the alternative would be strictly worse without venue access and strictly better with access after all action-specific costs. Related markets, pre-existing positions and benefits from the act belong in the comparison. A person barred from trading who starts flat and complies can acquire no covered position even if the market itself is large. The formulas address positions held to settlement. Closing and reopening positions requires a trading-path model.

\section{Two hard limits calibrated to a common target}
Consider a single one-dollar binary claim on the side the actor can cause to win. Take a positive \emph{admissible floor on acquisition price}, $\tau$, with $\tau\le p<1$. A minimum tick measures price increments; the floor must be established separately. Work in continuous units and exclude fees, leverage, offsets and trading before final settlement after the initial purchase. A constant stake limit $L$ permits $n\le L/p$. A constant contract-count limit $N$ permits $n\le N$.

\begin{proposition}
For a target $B>0$, the largest constant limits guaranteeing $W(n,p)\le B$ at every admissible entry price, with the full permitted position attainable at $\tau$, are
\[
 L^*=\frac{B\tau}{1-\tau}, \qquad N^*=\frac{B}{1-\tau}.
\]
At price $p$ the ratio of permitted counts under the count and stake rules is $N^*/(L^*/p)=p/\tau$. The two are equal at the floor and the count rule permits more units at every higher admissible price.
\end{proposition}
\begin{proof}
Maximising winning profit over the permitted position at a fixed price gives $L(1-p)/p$ under the stake rule and $N(1-p)$ under the count rule. Both decrease in $p$ and attain their maximum at $\tau$. Equating each maximum to $B$ gives the limits. The ratio follows by substitution.
\end{proof}
With indivisible contracts take floors of the continuous permitted counts; inclusion of feasible positions still holds, although the exact ratio can change. If a venue varies its cap with price, the pointwise count ceiling targeting $W$ directly is $B/(1-p)$. Its implementation would require rules for average price, transfers and netting.

\begin{table}[htbp]\centering\small
\caption{Permitted positions under two hard limits with the same worst-case winning profit.}\label{tab:cal}
\begin{tabular}{@{}rrrrr@{}}\toprule
Entry price & Units, stake limit & Units, count limit & Ratio & Profit at count limit\\
\midrule
\$0.01 & 100,000 & 100,000 & 1 & \$99,000\\
\$0.05 & 20,000 & 100,000 & 5 & \$95,000\\
\$0.50 & 2,000 & 100,000 & 50 & \$50,000\\
\$0.90 & $1{,}111\frac19$ & 100,000 & 90 & \$10,000\\
\bottomrule\end{tabular}\par
{\footnotesize The example uses $B=\$99{,}000$, $\tau=\$0.01$, $L^*=\$1{,}000$ and $N^*=100{,}000$.}
\end{table}

\paragraph{Other protection targets.}
With full control, $T=n(1-q_0)$. A winning-profit calibration also protects $T$ when $q_0=p$ and is conservative when $q_0\ge p$. If the baseline probability can be zero at any price, the largest constant limits protecting $T\le B$ are $(L,N)=(B\tau,B)$. With a price-independent bound $0\le\Delta q\le d$ and $0<d\le1$, they are $(B\tau/d,B/d)$, sharp if the upper shift and price floor can occur together. In all three calibrations $L=\tau N$, so the ratio of permitted quantities remains $p/\tau$. At $d=0$ this target imposes no finite cap. Insufficient market depth can prevent execution at the permitted size.

\section{Position controls in the filed contract terms}
Table~\ref{tab:terms} applies the same five-cent purchase price to selected one-dollar claims. The two presidential products provide the closest comparison. The Kalshi example concerns words spoken during a particular appearance. The Polymarket US product concerns an official announcement by the President or the administration. The former is a particular instance of a general mention template. Both examples concern presidential communications in 2026, with different criteria for settlement.

\begin{table}[htbp]\centering\small
\caption{Position controls for an outright, fully funded long at a hypothetical entry price of \$0.05. Gross payout is measured at the printed level, before fees.}\label{tab:terms}
\begin{tabularx}{\linewidth}{@{}P{33mm}YP{33mm}r@{}}\toprule
Product & Control and scope & Unit used & Gross payout\\ \midrule
Kalshi MENTION \cite{products,book} & \$25,000 accountability per strike per member & Loss exposure & \$500,000\\
Polymarket US PACUS \cite{pm} & \$25,000 accountability, no product limit & Face amount (inferred) & \$25,000\\
ForecastEx CPIY \cite{forecast} & 250,000 contracts in one forecast market for accountability & Contract count & \$250,000\\
PredictIt \cite{pi} & \$3,500 investment per participant per contract in the cited regime & Acquisition cost & \$70,000\\
Kalshi CPI, 2021 \cite{products} & \$25,000 position limit for the covered member & Maximum loss & \$500,000\\
\bottomrule\end{tabularx}
\end{table}

\paragraph{The two \$25,000 accountability levels.}
The MENTION amendment states the per-strike figure, a one-dollar contract size and a permitted price band of one to ninety-nine cents \cite[MENTION, pp.~2, 13]{products}. Kalshi rulebook versions 1.31 and 1.32 both define accountability in terms of potential loss on a held or controlled position \cite{book}. The archived v1.32 postdates the speech. Its definition agrees with the indexed v1.31 text and the earlier filed rulebook. For a single outright YES position acquired at five cents, \$25,000 of loss exposure corresponds to 500,000 units. The PACUS terms specify one dollar of notional size per contract, a \$25,000 notional-exposure level and separate margin based on the amount at risk. We read those clauses as 25,000 full contracts. The rulebook reviewed defines the accountability level by position size without supplying a separate formula for notional exposure \cite{pm,pmbook}. If the exchange applied price times quantity, PACUS would also give 500,000 units at five cents and the twentyfold difference would disappear.

\paragraph{Who can trade and what happens at the threshold.}
PACUS names restricted groups including the President and specified officials and staff with advance knowledge of the substance or timing of an announcement. Rule~7.2(i) also covers orders by those with sufficient influence and orders they solicit or direct. Under Rule~5.9(b) the exchange may request information at any time and can direct that a position above the threshold cease growing \cite{pm,pmbook}. Kalshi Rule~5.17(z) bars attempted and completed trades by someone with direct or indirect decision-making power or influence over the underlying outcome \cite{book}. We interpret this language as covering a speaker trading on their own words. The public MENTION terms refer to confidential appendices. They supply no equivalent public roster for that contract. A compliant person covered by the prohibition who starts flat has zero direct position from new trades in the contract. Under Rule~5.18 a position over the level can lead to reporting or a direction to refrain from increasing or to reduce the position. Rule~4.5(a) sets a default level ten times the ordinary figure for market makers on contracts where they have quoting obligations, unless Kalshi specifies otherwise \cite{book}. We use the ordinary published level throughout.

\paragraph{Other units.}
ForecastEx counts the paired YES and NO contracts on one question as a single market. Across 1,758 matched observations in the 30 daily CPIY files for November, the largest one-sided closing open interest was 7,035 contracts, or 2.814\% of its 250,000-contract accountability level \cite{forecast}. PredictIt's restriction concerns acquisition spend under the applicable staff letter. A subsequent price increase does not use additional investment capacity \cite{pi}. Kalshi's 2021 CPI product combined a hard loss limit and a one-cent floor, giving a historical single-leg gross-payout ceiling of \$2.5 million for a covered member at that floor. A later group amendment on price increments alone supplies no evidence that a different price floor applies to all of the election templates \cite{products,laterfilings}.

One omnibus amendment replaced hard limits with a \$250,000 accountability level across 40 political templates. Two later filings reproduced earlier hard-limit text. Appendix~\ref{app:filings} gives the template counts and filing chronology.

\section{Exposure bounds from public trading records}
\subsection{The holder, the traded quantity, and the price paid}
All single-side bounds concern a hypothetical participant who starts flat and holds a fully funded, unhedged position acquired through the reported on-venue trades. We exclude fees and unreported transfers. The public data identify market-wide quantities. They reveal neither an individual's holdings nor the prices at which that person could have assembled the entire position.
Let $OI_{jt}$ count matched outstanding units once for strike $j$ at time $t$. The outright net position of actor $i$ on either side satisfies $n_{ijt}\le OI_{jt}$. This is a bound on holdings in a realised state. A trade that creates a new pair changes that state. With an applicable hard loss limit $L$ and known average acquisition price $\bar p_i>0$, an unhedged long also satisfies $n_{ijt}\le\min\{OI_{jt},L/\bar p_i\}$. An accountability level supplies no such hard bound. A closing transaction price normally reveals little about the price a particular holder paid.

To test whether a holding could have reached the ordinary accountability level, we first bound the acquisition principal of the contracts held. For each disjoint interval $h$ with recorded volume $v_h$, let $u_h$ and $\ell_h$ be the high and low YES trade prices in dollars. Let $R$ be the remaining reported lifetime volume outside the priced buckets. One contract costs at most a dollar. The two bounds on single-side loss exposure at any time during the life of the strike are
\begin{equation}
 U_Y=\sum_h v_h u_h+R,\qquad U_N=\sum_h v_h(1-\ell_h)+R. \label{eq:screen}
\end{equation}
Each lot held by a participant must have been acquired. Counting every trade at the most expensive side price in its interval bounds the principal of that participant's remaining lots, even when those lots have changed hands. The bound can be loose because several participants trade and turnover includes sales that close positions. If $U_s$ falls below the threshold, the covered principal on side $s$ cannot reach it through these trades. A larger $U_s$ leaves threshold reachability unresolved.

\paragraph{A bound on outstanding contracts.}
Let $a$ and $b$ be matched open interest at the ends of an interval with volume $v$, and let $H$ denote peak matched open interest within it. Suppose each unit traded can create or extinguish at most one outstanding pair and all inventory changes are accounted for by these trades. Reaching $H$ from $a$ and then reaching $b$ requires at least $(H-a)+(H-b)$ units of volume. For a participant's outright holding $n_t$ and a mark $m_t\in[0,1]$,
\begin{equation}
 n_t m_t\;\le\; n_t\;\le\; H\;\le\; (a+b+v)/2. \label{eq:inventory}
\end{equation}
Each outstanding unit costs at most a dollar and is worth at most a dollar. The same quantity bound therefore bounds both the acquisition principal of units held simultaneously and their value at any such mark. Equation~(\ref{eq:screen}) can be tighter for a cheap side. Equation~(\ref{eq:inventory}) can be tighter when units turn over. For acquisition principal, either bound below the level suffices. Marked value requires the stock bound, the one-dollar volume bound, or a separately supported bound on the mark. The exchange documents reviewed here leave the precise valuation convention open.

\subsection{Presidential Veterans Day remarks}
We examined one completed speaking event selected retrospectively, \texttt{KXTRUMPMENTION-26NOV11}. All 29 strikes were created and opened on 11 November 2026. Twenty-eight refer to a word or group of words and one to nonqualification of the event \cite{kaldata}. There is one speech and one speaker. Across the 29 strikes, the lifetime volumes sum to 314,061.60 units. The 437 returned hourly buckets, including partial closing intervals, account for 311,237.81 units. For 27 strikes they reconcile exactly. We charge the remaining 2,618.76 and 205.03 units on the other two strikes at one dollar on each side.

\begin{table}[htbp]\centering\small
\caption{Reported activity in one speech. Single-side dollar bounds use equation~(\ref{eq:screen}). The common-clock and closing totals have different time coverage.}\label{tab:speech}
\begin{tabularx}{\linewidth}{@{}Yr@{}}\toprule
Quantity & Observation\\\midrule
Strikes with YES-side acquisition bound below \$25,000 & 29 of 29\\
Strikes with NO-side acquisition bound below \$25,000 & 28 of 29\\
All strikes, sum of open interest at 17:00 UTC & 179,181.67 contracts\\
All strikes, sum of open interest at their respective closes & 262,254.62 contracts\\
Crypto / Bitcoin, final open interest & 86,611.37 contracts\\
Crypto / Bitcoin, YES-side / NO-side bounds & \$1,054.99 / \$85,760.04\\
\bottomrule\end{tabularx}\end{table}

In the Crypto / Bitcoin strike, even allocating all recorded YES purchases to a single hypothetical holder gives a principal bound of \$1,054.99, or 4.22\% of the Kalshi level. At the final open interest, the whole YES side had a gross payout of \$86,611.37 \emph{if YES had won}. The contract settled NO. The same quantity is 346.45\% of the PACUS level under the face-value reading and 34.64\% of the ForecastEx count level. These are conversions of a single quantity. Neither venue listed the Kalshi position used in the calculation.

There were 411 complete hour-end observations within the individual trading windows, of which 393 included a closing trade price. The largest complete-hour OI for Crypto / Bitcoin was 85,006.69. Its final OI was higher. As the strikes closed at different times, summing the 29 final OIs gives a descriptive total across closes. At 17:00 UTC all strikes were still open and carried 179,181.67 units in aggregate. For signed holdings across these one-dollar strikes, linearity gives $T(\mathbf{n})=\sum_j n_j\Delta q_j$, even when outcomes are dependent. The per-strike rule allows exposures to the same speech to accumulate across words. Measuring one actor's incremental payoff would require the direction and size of that actor's holdings and the effect of the same action on each settlement probability. The one nonqualification strike has a different payoff condition.

\paragraph{Check against individual executions.}
We retrieved the full public trade history for each of the 29 strikes without filtering on block status \cite{kaldata}. None of the 16,832 unique trades was flagged as a block. Eighteen records carry timestamps up to 48 seconds after the reported strike close. We retained them in the lifetime totals. For every strike, the sum of trade quantities matched the reported lifetime volume exactly. Weighting the two complementary side prices by each executed quantity gives the same 29 YES and 28 NO exclusions. For Crypto / Bitcoin the sums are \$952.1301 on YES and \$85,674.2399 on NO, from 234 trades at YES prices of one to four cents. Thus recorded YES principal amounts to 3.81\% of the loss level. Marking every lifetime unit at the highest observed YES execution price gives at most $86{,}626.37\times0.04=\$3{,}465.0548$ for this side. A mark based on a different price source would require its own evidence. Across all 29 strikes the sums of YES and NO execution principal were \$83,685.74 and \$230,375.86, respectively, rounded to cents. Each is an event-wide upper bound for a hypothetical holder taking the same side on every strike. The reconciliation accounts for the published trade history even without an explicit statement about how other markets handle blocks in their candles. It cannot detect an unreported transfer or establish which trades any particular holder could execute.

\subsection{Earnings-call cohorts and protocol}
We selected word markets by the New York call date in the exchange's event label. The discovery frame on 6 December contained 17,445 series, of which 232 matched our earnings-mention filter. Their 705 event records are comparable in scale to the 691 calls across 225 companies catalogued on 18 November by Foley et al. \cite{foley}. A series and a company are different units, and the two snapshots were taken on different dates. We checked cohort coverage against the exchange's separate event and market listings \cite{kaldata}.

For the initial cohort, we recorded the selection rule before inspecting its trading data and retained all 37 labelled events for 2--8 November, covering 520 word strikes from 37 issuers. Four listings, with 70 strikes, refer to calls held outside those dates. For example, DoorDash moved its call from 4 November to 29 October, and the exchange retained the November label \cite{dates}. In the second cohort, the 11 Oklo strikes carried a 10 November label. All closed on 6 November, the date of the issuer's call \cite{dates}. Issuer sources date four of the 14 calls differently from their exchange labels (53 strikes). Oklo was the only call outside the labelled week. Strike closing dates differed from the event label in three of the 14 events (41 strikes). The denominators follow the exchange labels in both cohorts. Trading histories can therefore extend outside the corresponding calendar week.

For 9--15 November we fixed the same selection and hourly calculations and specified in advance a trade-level check of \emph{every} strike left unresolved on either side. The exact protocol has a verified RFC~3161 timestamp from Sectigo on 6 December at 17:01:34 UTC. The first new collection began at 17:02:00 UTC. The original catalogue already contained event metadata, and the first cohort's results were known when we chose the next week.

\begin{table}[htbp]\centering\small
\caption{Single-strike acquisition-principal screens. Entries in the last three rows count sides below \$25,000, shown as YES / NO. A cell counts each strike once per side.}\label{tab:earn}
\begin{tabular}{@{}lrr@{}}\toprule
Exchange-labelled dates & 2--8 November & 9--15 November\\\midrule
Events / listed word strikes & 37 / 520 & 14 / 174\\
Lifetime volume (contracts) & 856,973.72 & 286,624.52\\
Below level by volume alone & 519 / 519 & 173 / 173\\
Below level by hourly prices and volumes & 519 / 520 & 173 / 173\\
Below level after checking unresolved strikes on the tape & 520 / 520 & 173 / 174\\
\bottomrule\end{tabular}\end{table}

Table~\ref{tab:earn} distinguishes the original screen from the tape refinements. The first cohort's tape check was post hoc. The second cohort's was specified before collection. All 694 strikes were finalised and linked to the same filed terms. For each strike, hourly volumes summed to reported lifetime volume, the last open interest equalled the final reported stock, and the absolute change in open interest over each reported hourly interval stayed at or below its volume, carrying inventory through empty intervals. These are observable consistency checks on the assumptions in equation~(\ref{eq:inventory}).

\subsection{Single-strike bounds from volume, executions and inventory}
Table~\ref{tab:decisive} reports the volume screen and the three word contracts for which turnover alone was inconclusive. Tape costs count all purchases on the selected side. Stock bounds apply throughout a strike's life under the inventory assumptions.

\begin{table}[htbp]\centering\small
\caption{Tests for whether a position could reach the ordinary \$25,000 single-strike accountability level. Tape entries are total YES and NO acquisition principal in dollars. Stock entries are upper bounds in one-dollar units.}\label{tab:decisive}
\begin{tabularx}{\linewidth}{@{}P{29mm}P{37mm}P{27mm}Y@{}}\toprule
Case & Tape principal, YES / NO & Stock, hourly / minute & What settles the acquisition-cost test\\\midrule
692 call strikes and 28 speech strikes & --- & --- & Volume rules out both sides on every strike.\\\addlinespace[2pt]
Quantum (AAOI) & 21,392.8453 / 14,905.1347 & 24,818.75 / 21,249.835 & Tape excludes both sides. Stock also suffices.\\\addlinespace[2pt]
TikTok (YETI) & 27,644.4072 / 14,967.1428 & 21,794.83 / 6,014.765 & Tape excludes NO. Stock also excludes YES.\\\addlinespace[2pt]
Crypto / Bitcoin (speech) & 952.1301 / 85,674.2399 & --- & Tape excludes YES. NO remains unresolved.\\
\bottomrule\end{tabularx}\end{table}

For Quantum, 243 trades reconciled to lifetime volume. On hourly observations, peak inventory was bounded by 24,818.75 units, only 181.25 below 25,000. We recomputed the bound with one-minute candles across the full trading lives of Quantum and YETI. For both strikes the executions reproduced every minute's volume and the minute inventories reconciled to the hourly endpoints. Quantum's largest minute bound was 21,249.835, for the minute ending 6 November at 06:09 UTC. This leaves room for turnover within the minute and gives a margin of 3,750.165 units below the level.

On YETI, the 594 executions accounted for 42,611.55 units. Of these, 40,348.52 (94.7\%) traded in the hour ending 11 November at 10:00 UTC, while open interest rose by 2,763.24 units, from 238.95 to 3,002.19. The largest minute bound was 6,014.765 units, in the minute ending 09:31 UTC that day. The prespecified tape test left YES unresolved. The inventory calculation and its minute refinement were both post hoc. Combined with the volume test on 692 strikes, the two inventory bounds also place the marked value of any single covered side below \$25,000 on all 694 corporate strikes, for marks of at most one dollar per unit.

\subsection{Word rules and event-wide payouts}
\paragraph{Qualifying speakers and mention counts.}
Every corporate strike counts eligible words spoken by any representative of the issuer, explicitly including the call operator, within the covered call or broadcast. The rules include the question-and-answer session. The strike labels require one qualifying mention in 682 cases, at least two in four, and at least three in eight. One covered representative could in principle reach the required count alone. For NO under ordinary binary settlement, the combined count across covered speakers must remain below the stated requirement. This asymmetry makes the YES-side exposure pertinent to a speaker able to add the requisite words. It supplies no estimate of $\Delta q$. Under our reading of Kalshi Rule~5.17(z), a person with influence over the underlying outcome is prohibited from trading or attempting to trade the relevant contract, directly or indirectly \cite{book,products}.

\paragraph{A contract-count bound for the incentive model.}
At one dollar per winning contract, $OI_j$ bounds the gross winning payout to a hypothetical holder of the entire selected side of strike $j$. For positions held at common time $t$, $|T|\leq\sum_j OI_{jt}|\Delta q_j|$. Unknown probability shifts, restrictions on ownership and dependence among word outcomes can make this bound loose. A stock measured after trading is informative about realised exposure. It does not measure the maximum attainable gain from a trade placed before the speaker acts.

\begin{table}[htbp]\centering\small
\caption{One-sided face amount for a hypothetical holder allocated the entire terminal inventory of each selected side. Units are one-dollar contracts. Terminal event sums use each strike's own close.}\label{tab:inventory}
\begin{tabularx}{\linewidth}{@{}Yrr@{}}\toprule
Inventory measure & 2--8 November & 9--15 November\\\midrule
Median at an individual strike's close & 917.98 & 742.465\\
Maximum at an individual strike's close & 21,249.37 & 10,542.90\\
Strikes with at least 5,000 units at the close & 15 / 520 & 4 / 174\\
Median sum of closing inventories per event & 15,155.66 & 11,890.655\\
Maximum sum of closing inventories per event & 52,199.46 & 39,427.95\\
\bottomrule\end{tabularx}\end{table}

The largest individual stocks were Quantum in the first cohort and eToro's PERP strike in the second. The largest terminal sums were CAVA and Paramount Skydance, respectively. Every event had at least two different strike-closing times. The terminal sums bound the combined gross payments to a hypothetical portfolio held through those individual closes, for a specified choice of one side per strike. They do not establish the stock at one common time, that every chosen side could win together, or that the whole inventory was available to one trader.

For a simultaneous comparison, we reconstructed inventory at the last whole UTC hour before the first strike closed in each event, when all its strikes were open. An omitted bucket was carried forward only under the zero-trade assumption with full lifetime-volume reconciliation. The median and maximum across events were 14,988.14 and 50,137.44 in the first cohort, and 11,786.045 and 39,427.95 in the second. All constituent stocks were reported directly at that hour in 17 of 37 and two of 14 events, respectively. These snapshots may already follow some utterances.

For the initial cohort's AMD market on \emph{Agentic AI}, one side at the close represented 6,707.75 units of gross face value. Yet the hourly YES acquisition-principal bound was only \$1,144.13. The corresponding NO bound was \$6,566.47, both amounts rounded upward to cents. The asymmetry seen in the presidential speech thus also appears in a corporate word market.

\paragraph{Allowing the same person to hold several words.}
A single participant could own several legs. For a given event we sum $U_{jY}$ for an all-YES position and $U_{jN}$ for an all-NO position. For an arbitrary choice of one side per word the bound is $\sum_j\max(U_{jY},U_{jN})$. Each sum conservatively uses market-wide purchase flows. A portfolio need not be profitable, executable, or held by any one person to satisfy these inequalities. We use \$25,000 here as a common scale for comparing portfolios. The published accountability clause applies separately to each strike.

In the first cohort the hourly sum was below the reference on 32 of 37 all-YES portfolios and 31 all-NO portfolios. Both uniform directions fell below it in 31 events. The other six had at least one direction for which the bound was inconclusive. Allowing the side to vary across words gave an exclusion in 30 events. In the second cohort the corresponding four counts were 13, 12, 12 and 11 out of 14. Thus a per-strike exclusion does not generally carry over to the event. An inconclusive sum is compatible with dispersed ownership and small positions for every trader.

\section{Interpretation}
The July model relates an actor's trading incentive to a position and a change in settlement probability. Public trades can constrain the position even when the actor's identity and capacity to influence the outcome are unknown. Within the first earnings cohort, the ordinary \$25,000 per-strike loss level could not have been reached on either side through the reported purchases, under the fully funded acquisition-principal interpretation. In the second cohort, the prespecified purchase-cost test left YETI YES unresolved. Once reported inventory and volume were combined, the resulting stock bound also excluded a threshold-sized outright holding there. The gross flow on that side shows why testing acquisition cost across all transactions sometimes requires an inventory check. This is a statement about the scale of the level relative to recorded trading. Other surveillance powers apply at smaller positions. The data identify neither the effect of those powers nor what trading would have occurred under different rules \cite{book,staff}.

Trade prices and principal also matter when a market is active. The small YES acquisition cost of the speech contract leaves room for a much larger payout if the relevant word is uttered. Combining contracts that reference one event requires the holdings on each side, a common decision time and the probability shifts attributable to the same action. Which outcomes can occur together further constrains the payoff. Determining that maximum for an individual would require evidence on acquisition, eligibility, related positions, and the costs and outside benefits of acting.

Zitzewitz documents discrepancies and longshot overpricing under PredictIt's historical \$850 investment cap. The Commission cites this evidence when discussing the potential cost of tighter limits to price formation \cite{z,final}. Proposition~1 shows how the unit of a limit changes permitted quantities at a given price even with the same worst-case protection target. Its implications for prices or liquidity require independent evidence. Forecasting open interest at listing would likewise require a forecast made with information available at that date.

Foley et al. study when earnings-call words become predictable in prices, and Cabrera Ordonez studies calibration and returns in mention markets \cite{foley,cabrera}. Earlier work models corporate outcome influence and examines trading around settlement \cite{ott,dai}. The public trading record bounds the position $n$ in equation~(\ref{eq:incr}). Estimating the gain from a particular action also requires its effect on settlement probability, $q_1-q_0$.

\section*{Data sources}
The speech and earnings-call observations come from Kalshi's public market listings, executions and open-interest records \cite{kaldata}. The CPIY observations come from ForecastEx's daily price files \cite{forecast}.

\appendix
\section{Version history of the filed provisions}\label{app:filings}
On 12 May 2026 Kalshi submitted an omnibus amendment for 40 political templates. The CFTC index records certification on 27 May. The letter gives 28 May as the intended effective date \cite{mayfiling}. The 40 clean clauses all specify a \$250,000 accountability level per strike per member. In the redlines, 36 prior limits have separate ordinary and eligible contract participant (ECP) figures, and four have a single figure. Table~\ref{tab:filings} groups the 40 templates by their previous limits. The new printed number is lower than the old ordinary figure in 38 cases and higher in two. The two increases concern ECADVANTAGE and LEADERSHIP. The replacement of a hard cap by a supervisory threshold prevents this numerical ordering from establishing a direction of change in allowable exposure.

\begin{table}[htbp]\centering\small
\caption{Previous limits replaced by a \$250,000 accountability level in the May filing. Each row counts templates in the same regulatory decision.}\label{tab:filings}
\begin{tabular}{@{}rrr@{}}\toprule
Previous ordinary limit & Separate ECP limit & Templates\\\midrule
\$25,000 & --- & 2\\ \$7 million & --- & 2\\
\$1 million & \$10 million & 7\\
\$3 million & \$50 million & 23\\
\$7 million & \$100 million & 6\\\midrule
 & Total & 40\\\bottomrule
\end{tabular}\end{table}

For each template we recorded the product identifier, the amounts and the scope of the provision by member and strike. An independent extraction based on text positions and revision marks in the redlines agreed on all 320 entries. Translating these clauses into an operative limit for a particular member would further require its status, any exchange-specific instruction and the applicable programme terms.

\paragraph{Subsequent filings.}
The exchange's public notice directory contained 695 objects. We screened all 394 with archive modification dates from 12 May through 6 December for the 40 exact product identifiers and read all 41 matching documents. One was the original filing and seven were subsequent targeted documents. The latter yield eight document--template pairs for six templates. For the remaining 34 templates the search found no targeted record. The search covered amendments that named a product identifier and appeared in the directory. A second search of the 394 documents returned the same 41 matches. For the May filing and the seven later targeted documents, the CFTC-hosted PDFs matched the exchange copies byte for byte \cite{laterfilings}.

HOUSEPARTYNOM, in a letter dated 4 September (certified 21 September), again printed the former \$3 million and \$50 million limits. POWER, in a letter dated 15 October (certified 29 October), printed the former \$7 million and \$100 million limits. Three later letters print the May accountability level, beginning with ATTYGEN on 21 October, then PRESPARTY on 25 October and PRESNOM on 13 November. SEATSCONGRESS says the level is unchanged without repeating the amount. A separate tick-size amendment names PRESNOM and PRESPARTY without giving a numeric level. Both old limits thus reappear in letters dated before 21 October, and all three \$250,000 restatements occur on or after that date. This ordering is consistent with an outdated template corrected in mid-October. The filings do not establish when a text was corrected or which provision was enforced for either product \cite{laterfilings}.

\end{document}